\documentclass[journal,twoside,web]{ieeecolor}
\usepackage{xcolor}
\definecolor{nblue}{rgb}{0,0.263,0.576}
\definecolor{mblue}{rgb}{0.075,0.541,0.855}
\usepackage{generic}
\usepackage{cite}

\usepackage{graphics}
\usepackage{graphicx}
\usepackage{epsfig}
\usepackage{diagbox}
\usepackage{amssymb}
\usepackage{amsmath,amssymb,amsfonts}
\usepackage{amsmath,amsfonts}
\usepackage{array}
\usepackage{multirow}
\usepackage{algorithm,float}
\usepackage{epsfig,epstopdf}
\usepackage{textcomp}
\usepackage{booktabs}
\usepackage{algorithm}
\usepackage{algpseudocode}
\usepackage[colorlinks,linkcolor=blue,citecolor=blue]{hyperref}

\DeclareMathOperator{\rank}{rank}
\newcommand{\R}{\mathbb R}
\newtheorem{theorem}{Theorem}
\newtheorem{example}{Example}

\newtheorem{lemma}{Lemma}
\newtheorem{assumption}{Assumption}
\newtheorem{remark}{Remark}

\newtheorem{problem}{\textbf{Problem}}

\allowdisplaybreaks[4]

\definecolor{journalblue}{RGB}{0,128,172}
\AtBeginDocument{\hypersetup{linkcolor=journalblue,citecolor=journalblue,urlcolor=journalblue}}
\begin{document}

\title{Beyond Full Row Rank: Online Input Design for Data-driven Control}
\author{Yishu Wang, \IEEEmembership{Member, IEEE}, Jianquan Lu, \IEEEmembership{Senior Member, IEEE},
     Daniel W. C. Ho, \IEEEmembership{ Life Fellow, IEEE}
\thanks{This work was partially supported by the National Natural Science Foundation of China under Grant 62373105, the Natural Science Foundation of Jiangsu Province under Grant BK20240009, and the Jiangsu Provincial Scientific Research Center of Applied Mathematics under Grant BK20233002. \textit{(Corresponding Author: Jianquan Lu.)}}
\thanks{Yishu Wang and Jianquan Lu are with the School of Mathematics, Southeast University, Nanjing 210096, China (e-mail: wongyisu@gmail.com; jqluma@seu.edu.cn).
}
\thanks{Daniel W. C. Ho is with the Department of Mathematics, City University of Hong Kong, Hong Kong, China (e-mail: madaniel@cityu.edu.hk).}
}

\maketitle

\begin{abstract}
Full row rank of the (state, input) data matrix is an important condition in many data-driven control methods. For unknown linear systems subject to process disturbances, related studies often assume that data satisfying this condition have already been collected. This paper investigates how to obtain such data through online input design for the systems. In particular, the proposed algorithm provides a stronger guarantee than full row rank: without requiring the disturbance bound, it ensures that the smallest singular value of the data matrix reaches any prescribed lower bound in finitely many steps. 
Thus, for a sufficiently large lower bound, the input design yields data that ensure common quadratic stabilization of all consistent systems.
Numerical results show the advantage of the proposed method in obtaining larger minimum singular values.
\end{abstract}


\section{Introduction}
The design of controllers directly from data has received considerable attention~\cite{vanWaarde2025Book, DePersis2020,Markovsky2021}. 
Several fundamental studies show how control objectives can be achieved using a given batch of input and state data~\cite{Bisoffi2022,9308978,VanWaarde2020DataInformativity}. In many formulations for linear systems, full row rank of the (state, input) data matrix is an important condition. Coulson et~al.~\cite{Coulson2023} further highlight that a small minimum singular value of the data matrix can adversely affect controller design. 
This raises an input design problem: how to generate data that satisfy both rank conditions and quantitative requirements on their singular values.

A classical approach to ensuring data rank conditions is based on persistency of excitation. 
For a controllable linear system with $n$ states and $m$ inputs, Willems et al.'s fundamental lemma guarantees that a noise-free trajectory generated by an input persistently exciting of order $n+1$ yields a (state, input) data matrix of full row rank $n+m$~\cite{Willems2005}.
Such inputs can be constructed before collecting data, including by simple sequences of discrete impulses~\cite{Alsalti2023}. These studies provide offline methods to enforce a data rank condition.

In contrast, online input design uses the data already collected to select subsequent inputs. In~van Waarde~\cite{vanWaarde2022}, this idea leads to an input rule that guarantees full row rank of the data matrix after exactly $n+m$ samples, the minimum required for that rank condition. 
Online input design has also been used to construct shortest experiments for linear system identification from input-output data~\cite{Camlibel2025}.
These guarantees are established for noise-free dynamics.

However, in the presence of process disturbances, persistently exciting inputs need not yield a (state, input) data matrix of full row rank. Moreover, even a full row rank data matrix may have an arbitrarily small minimum singular value. The latter quantity determines the amplification of disturbances in data-based estimation. Related work studies active learning under bounded disturbances by reducing an upper bound on the volume of the set of systems consistent with the data~\cite{Feng2026}. Chatzikiriakos et~al.~\cite{chatzikiriakos2026high} derive sample complexity bounds for active identification from a known finite set of systems under Gaussian process noise. Quantitative versions of the fundamental lemma relate input excitation to lower bounds on data singular values~\cite{Coulson2023,Berberich2023}. 
However, it remains an open problem how to design inputs online so that, despite unknown disturbances, the smallest singular value of the data matrix satisfies any prescribed positive lower bound in finitely many steps.

This technical note is aimed at addressing this problem. Starting from an empty data record, we use a sparse input sequence over successive time intervals. After each step, we stop if the smallest singular value of the cumulative data matrix is at least the prescribed value. If the algorithm has not stopped by the end of an interval, we scale the input for the next interval. We prove finite termination for any prescribed positive singular value bound, with explicit bounds on the sample count and maximum input norm.
We also prove that, for a sufficiently large prescribed value, all systems consistent with the data collected by the proposed input design algorithm admit a common quadratically stabilizing feedback.

The remainder of this paper is organized as follows. Section \ref{sec2} introduces the model and problem. Section \ref{sec3} establishes a data bound, while Section \ref{sec4} presents the online input design method and proves finite termination. Section \ref{sec5} provides numerical examples, and Section \ref{sec6} concludes the paper.

\textit{Notation:} 
For a matrix $D$, $D^\dagger$, $\rank D$, and $\ker D$ denote its Moore--Penrose inverse, rank, and kernel. Its smallest singular value is $\sigma_{\min}(D)=\sqrt{\lambda_{\min}(DD^\top)}$. $I_k$ is the $k\times k$ identity and $e_i$ the $i$th standard basis vector. For symmetric matrices, $\succeq$ is the positive semidefinite order and $\lambda_{\min}$ the smallest eigenvalue.

\section{Problem Formulation}\label{sec2}
\subsection{System Description}
Consider the discrete-time system
\begin{align}
    x_{t+1}&=Ax_t+Bu_t+d_t,\qquad t\in\mathbb Z_{\ge0}, \label{eq:system}
\end{align}
where $x_t\in\R^n$ is the state, $u_t\in\R^m$ is the input, and $d_t\in\R^n$ is the process disturbance. The matrices $A\in\R^{n\times n}$ and $B\in\R^{n\times m}$ are unknown.
The state is measured exactly at each time step, whereas the process disturbance is unmeasured.

We consider systems and disturbances satisfying the following assumption.
\begin{assumption}\label{assumption1}
    The pair $(A,B)$ is controllable. The disturbances satisfy $\|d_t\|\le\bar d$ for some \textit{unknown} but \textit{finite} $\bar d\ge0$.
\end{assumption}

After $T$ input steps, define
\begin{align*}
    X_{-,T}&=[\,x_0\ \cdots\ x_{T-1}\,],
    &X_{+,T}&=[\,x_1\ \cdots\ x_T\,],\\
    U_{-,T}&=[\,u_0\ \cdots\ u_{T-1}\,],
    &D_T&=[\,d_0\ \cdots\ d_{T-1}\,].
\end{align*}
With $\Theta=[\,A\ B\,]$ and $w_t=\begin{bmatrix}x_t\\u_t\end{bmatrix}$, these matrices satisfy
\begin{align}
    &W_T =[\,w_0\ \cdots\ w_{T-1}\,]=
    \begin{bmatrix}
        X_{-,T}\\U_{-,T}
    \end{bmatrix}\in\R^{(n+m)\times T},   \notag\\
    &X_{+,T}=\Theta W_T+D_T. \label{eq:data}
\end{align}
Initially, $W_0\in\R^{(n+m)\times0}$ is empty, with $\sigma_{\min}(W_0)=0$. 

\subsection{Design Objective}\label{sec:objective}
Several methods for controller design from noisy data require $W_{T}$ to have full row rank (see~Bisoffi et~al.~\cite{Bisoffi2022} and van Waarde et~al.~\cite[Theorem~6.26]{vanWaarde2025Book}). 
Without disturbances, this condition uniquely determines the system matrices from~\eqref{eq:data}:
\begin{align*}
    \Theta \equiv\widehat\Theta_T= X_{+,T}W_T^\dagger. 
\end{align*}     
With disturbances, all models $\widetilde{\Theta}=[\,\widetilde{A}\ \widetilde{B}\,]$ consistent with the data are contained in a bounded ellipsoid \cite{Bisoffi2022}:
\begin{align}
\mathcal C=\bigl\{\widetilde\Theta: (\widetilde\Theta-\widehat\Theta_T) W_TW_T^\top(\widetilde\Theta-\widehat\Theta_T)^\top\preceq S_T\bigr\},
\end{align}
where $ S_T = T\bar{d}^{\,2}I_n - (X_{+,T} - \widehat{\Theta}_T W_T)(X_{+,T} - \widehat{\Theta}_T W_T)^\top$.
Thus, a controller designed from the data must account for this uncertainty. Two difficulties arise when collecting such data.

First, an input that guarantees full row rank without disturbances may fail to do so in their presence.
For $U=[\,u_0\ \cdots\ u_{T-1}\,]$ with $T\ge n+1$, its depth-$(n+1)$ Hankel matrix is
\begin{align*}
    H_{n+1}(U)&=\begin{bmatrix}
        u_0&u_1&\cdots&u_{T-n-1}\\
        u_1&u_2&\cdots&u_{T-n}\\
        \vdots&\vdots&&\vdots\\
        u_n&u_{n+1}&\cdots&u_{T-1}
    \end{bmatrix}.
\end{align*}
The input is persistently exciting of order $n+1$ if $H_{n+1}(U)$ has full row rank. For controllable systems without process disturbances, this persistently exciting condition guarantees $\rank W_T=n+m$~\cite{Willems2005}. The following example shows why the same guarantee does not extend to bounded disturbances.

\begin{example}\label{example:disturbance}
    Consider $x_{t+1}=u_t+d_t$ with $x_0=0$ and $(u_0,u_1,u_2)=(0,1,0)$. This input is persistently exciting of order 2, since
    \begin{align*}
        H_2(U_{-,3})=\begin{bmatrix}0&1\\1&0\end{bmatrix}.
    \end{align*}
    Without disturbances, the data matrix is
    \begin{align*}
        W_3=\begin{bmatrix}0&0&1\\0&1&0\end{bmatrix},\qquad \rank W_3=2.
    \end{align*}
    With the bounded disturbance $(d_0,d_1,d_2)=(0,-1,0)$, the same input gives
    \begin{align*}
        W_3=\begin{bmatrix}0&0&0\\0&1&0\end{bmatrix},\qquad \rank W_3=1.
    \end{align*}
    Thus, persistency of excitation of the input alone does not guarantee full row rank of the collected data.
\end{example}

However, full row rank alone does not ensure that the systems consistent with noisy data have a common stabilizing feedback gain. The next example links this second difficulty to a small minimum singular value of $W_T$.

\begin{example}\label{example1}
    Consider the collected data $(u_0,u_1)=(\varepsilon,0)$ and     $(x_0,x_1,x_2)=(0,\varepsilon,\bar d)$.
    The data matrix satisfies
    \begin{align*}
        W_2&=\begin{bmatrix}0&\varepsilon\\ \varepsilon&0\end{bmatrix},
        &\rank W_2&=2,
        &\sigma_{\min}(W_2)&=\varepsilon.
    \end{align*}
    These data are consistent with both scalar models
    \begin{align*}
        x_{t+1}&=u_t+d_t,
        &(d_0,d_1)&=(0,\bar d),\\
        x_{t+1}&=2x_t+u_t+d_t,
        &(d_0,d_1)&=(0,\bar d-2\varepsilon),
    \end{align*}
    where $0<\varepsilon\le\bar d$. Both disturbance sequences satisfy $|d_t|\le\bar d$. Both systems are controllable.  A common stabilizing feedback $u_{t}=Kx_{t}$ would require
    \begin{align*}
        K\in(-1,1),\qquad K\in(-3,-1),
    \end{align*}
    respectively. These intervals are disjoint, so no common stabilizing gain exists. The data cannot distinguish between the two models, whose admissible disturbance sequences differ only in $d_1$. Thus, full row rank does not prevent this ambiguity when $\sigma_{\min}(W_2)=\varepsilon$ is small relative to the disturbance bound.
    
\end{example}

The same issue appears in estimation from disturbed data~\cite{Coulson2023}. If $W_T$ has full row rank, then, by~\eqref{eq:data}, the estimate
$\widehat\Theta_{T}=X_{+,T}W_T^\dagger$ satisfies
\begin{align}
    \|\widehat\Theta_{T}-\Theta\| &\le\frac{\|D_T\|}{\sigma_{\min}(W_T)}\le\frac{\sqrt{T}\bar d}{\sigma_{\min}(W_T)}. \label{eq:ls}
\end{align}
The denominator in~\eqref{eq:ls} quantifies the amplification of disturbance in the estimate.
This motivates a prescribed positive lower bound on $\sigma_{\min}(W_T)$, rather than a rank condition alone. 
    
We therefore seek an online input design that reaches the prescribed bound in finite time without knowing the system matrices or the disturbance bound.

\begin{problem}\label{problem1}
    Suppose that Assumption~\ref{assumption1} holds. Given $\beta>0$, design online inputs and a stopping criterion such that, starting from $W_0$, the experiment terminates at a finite time $T$ with
    \begin{align}
        \sigma_{\min}(W_T)&\ge\beta \label{problem1_1}.
    \end{align}
\end{problem}

\section{Preliminary Results}\label{sec3}
This section relates the amplitude of a sparse input sequence to the smallest singular value of the resulting state-input data matrix. This bound is used to establish finite termination in Section~\ref{sec4}.

\subsection{Input Sequence}
Set
\begin{align}
    N&=m(n+1)+n=(m+1)(n+1)-1. \label{eq:length}
\end{align}
We adopt the impulse sequence of~Alsalti et~al.~\cite[Theorem~2]{Alsalti2023} with excitation order $n+1$ and length~\eqref{eq:length}:
\begin{align}
    V&=[\,v_0\ \cdots\ v_{N-1}\,], \label{eq:V}
\end{align}
where
\begin{align}
    v_k&=\begin{cases}
        e_i,&k=i(n+1)-1,\quad i=1,\ldots,m,\\
        0,&\text{otherwise}.
    \end{cases} \label{eq:template}
\end{align}
For example, $n=m=2$ gives $V=(0,0,e_1,0,0,e_2,0,0)$.

The following property, recalled from~Alsalti et~al.~\cite[Theorem~2 and Remark~1]{Alsalti2023}, quantifies the input excitation in terms of its amplitude. It is also used to bound  the smallest singular value of the state-input data matrix in Lemma~\ref{lemma2}.

\begin{lemma}\label{lemma1}
    The input~\eqref{eq:V}--\eqref{eq:template} satisfies $H_{n+1}(V)H_{n+1}(V)^\top=I_{m(n+1)}$.
    Consequently, $\sigma_{\min}(H_{n+1}(\alpha V))=\alpha$ for every $\alpha>0$.
\end{lemma}
\begin{proof}
    By~\eqref{eq:length}, $H_{n+1}(V)$ is square of order $m(n+1)$. Grouping its columns by input channel gives the structure \setlength{\arraycolsep}{4pt}
    \begin{align*}
        H_{n+1}(V)=\left[\begin{array}{ccccccccc}
            0&0&\cdots&e_1&\cdots&0&0&\cdots&e_m\\
            \vdots&\vdots&&\vdots&&\vdots&\vdots&&\vdots\\
            0&e_1&\cdots&0&\cdots&0&e_m&\cdots&0\\
            e_1&0&\cdots&0&\cdots&e_m&0&\cdots&0
        \end{array}\right].
    \end{align*}
    Hence $H_{n+1}(V)$ is a permutation matrix. Its rows are orthonormal, and scaling by $\alpha$ gives the singular value $\alpha$.
\end{proof}


\subsection{Singular Value Bound}
The next result connects the input excitation of Lemma~\ref{lemma1} to the state-input data of the unknown system under bounded process disturbances. We use the characteristic-polynomial argument of~Berberich et~al.~\cite[Lemma II.1 and Theorem III.2]{Berberich2023} to obtain explicit constants for the disturbances. 

\begin{lemma}\label{lemma2}
    Under Assumption~\ref{assumption1}, there are constants $\mu>0$, $P\ge1$, and $C\ge0$, depending only on $A,B,n,m$, such that, for any $s\in\mathbb Z_{\ge0}$, any starting state $x_s\in\R^n$, and $\alpha>0$,
    the input $u_{s+k}=\alpha v_k$, $0\le k<N$, gives
    \begin{align}
        \sigma_{\min}(W_{s:s+N-1})
        &\ge\frac{\mu\alpha-C\bar d}{P},
        \label{lemma2_1}
    \end{align}
    where $W_{s:s+N-1}=[\,w_s\ \cdots\ w_{s+N-1}\,]$.
\end{lemma}

\begin{proof}
    \textit{Step 1: Eliminate the state term.}
    Let $p_A(z)=\sum_{i=0}^n c_i z^i$ be the characteristic polynomial of $A$, with $c_n=1$, and define
    \begin{align}
        F_k&=\sum_{i=k+1}^n c_iA^{i-1-k},\qquad 0\le k<n. \label{lemma2.1}
    \end{align}
    For $0\le i\le n$, repeated substitution in~\eqref{eq:system} gives
    \begin{align*}
        x_{t+i}&=A^ix_t+\sum_{k=0}^{i-1}A^{i-1-k}(Bu_{t+k}+d_{t+k}),
    \end{align*}
    where the sum is empty for $i=0$. Multiplication by $c_i$, summation over $i$, and the Cayley--Hamilton identity give
    \begin{align}
        \sum_{i=0}^n c_ix_{t+i}&=p_A(A)x_t+\sum_{i=1}^n\sum_{k=0}^{i-1}c_iA^{i-1-k}(Bu_{t+k}+d_{t+k}) \notag\\
        &=\sum_{k=0}^{n-1}\left(\sum_{i=k+1}^n c_iA^{i-1-k}\right)(Bu_{t+k}+d_{t+k}) \notag\\
        &=\sum_{k=0}^{n-1}F_kBu_{t+k}+\sum_{k=0}^{n-1}F_kd_{t+k}. \label{lemma2.2}
    \end{align}
    Thus the filtered state depends on the inputs and disturbances in the window, with no term containing $x_t$.
    
    \textit{Step 2: Use controllability to obtain $\mu>0$.}
    For $q=\begin{bmatrix}\xi\\\eta\end{bmatrix}\in\R^{n+m}$, set $r_t=\xi^\top x_t+\eta^\top u_t$ and introduce
    \begin{align}
        M&=\begin{bmatrix}
            B^\top F_0^\top&c_0I_m\\
            \vdots&\vdots\\
            B^\top F_{n-1}^\top&c_{n-1}I_m\\
            0_{m\times n}&I_m
        \end{bmatrix}\in\R^{m(n+1)\times(n+m)}. \label{lemma2.3}
    \end{align}
    The blocks of $Mq$ are the coefficients of $u_t,\ldots,u_{t+n}$ in the filtered scalar data $\sum_{i=0}^n c_i r_{t+i}$. We first show that $M$ has full column rank. Suppose $Mq=0$. The last block row  of~\eqref{lemma2.3} gives $\eta=0$, and the other rows give $\xi^\top F_kB=0$ for $0\le k<n$. For $0\le\ell<n$, definition~\eqref{lemma2.1} yields
    \begin{align*}
        F_{n-1-\ell}&=A^\ell+\sum_{r=0}^{\ell-1}c_{n-\ell+r}A^r.
    \end{align*}
    For $\ell=0$, this implies $\xi^\top B=0$. If $\xi^\top A^rB=0$ for $0\le r<\ell$, then
    \begin{align*}
        0&=\xi^\top F_{n-1-\ell}B=\xi^\top A^\ell B+\sum_{r=0}^{\ell-1}c_{n-\ell+r}\xi^\top A^rB=\xi^\top A^\ell B.
    \end{align*}
    Induction gives $\xi^\top[\,B\ AB\ \cdots\ A^{n-1}B\,]=0$. Note that $(A,B)$ is controllable, which means
    \begin{align}
        \rank[\,B\ AB\ \cdots\ A^{n-1}B\,]&=n. \label{eq:controllability}
    \end{align}
    By~\eqref{eq:controllability}, $\xi=0$, and hence $q=0$. We may therefore set
    \begin{align}
        \mu&=\sqrt{\lambda_{\min}(M^\top M)}>0,\qquad P=\sum_{i=0}^n|c_i|\ge1, \notag\\
        C&=\sqrt{N-n}\sum_{k=0}^{n-1}\|F_k\|. \label{lemma2.4}
    \end{align}
    In particular, $\|Mq\|\ge\mu\|q\|$.
    
    \textit{Step 3: Compare input excitation with disturbances.} We express the filtered data as an input contribution plus a bounded disturbance term. Write $Mq=\begin{bmatrix}h_0\\\vdots\\h_n\end{bmatrix}$, where each $h_i\in\R^m$. By~\eqref{lemma2.2} and~\eqref{lemma2.3},
    \begin{align}
        \sum_{i=0}^n c_ir_{t+i}&=\sum_{i=0}^n h_i^\top u_{t+i}+\sum_{k=0}^{n-1}\xi^\top F_kd_{t+k}. \label{lemma2.5}
    \end{align}
    Let $L=N-n=m(n+1)$ and $r=\begin{bmatrix}r_s\\\vdots\\r_{s+N-1}\end{bmatrix}=W_{s:s+N-1}^\top q$.
    For $0\le i\le n$, define the selection matrix
    \begin{align*}
        S_i&=[\,0_{L\times i}\ I_L\ 0_{L\times(n-i)}\,]\in\R^{L\times N}.
    \end{align*}
    Then $\|S_i\|=1$ and $S_ir=\begin{bmatrix}r_{s+i}\\\vdots\\r_{s+i+L-1}\end{bmatrix}$.
    Stacking~\eqref{lemma2.5} for $t=s,\ldots,s+L-1$ gives
    \begin{align}
        \sum_{i=0}^n c_iS_ir&=H_{n+1}(\alpha V)^\top Mq+\nu, \label{lemma2.6}
    \end{align}
    where $\nu\in\R^L$ has entries
    \begin{align*}
        \nu_j&=\sum_{k=0}^{n-1}\xi^\top F_kd_{s+j+k},\qquad 0\le j<L.
    \end{align*}
    Lemma~\ref{lemma1} gives
    \begin{align*}
        \|H_{n+1}(\alpha V)^\top Mq\|^2&=q^\top M^\top H_{n+1}(\alpha V)H_{n+1}(\alpha V)^\top Mq\\
        &=\alpha^2\|Mq\|^2\ge\alpha^2\mu^2\|q\|^2.
    \end{align*}
    The selection and disturbance terms satisfy
    \begin{align}
        \left\|\sum_{i=0}^n c_iS_ir\right\|&\le\sum_{i=0}^n|c_i|\|S_ir\|\le P\|W_{s:s+N-1}^\top q\|, \notag\\
        |\nu_j|&\le\bar d\|\xi\|\sum_{k=0}^{n-1}\|F_k\|, \notag\\
        \|\nu\|^2&=\sum_{j=0}^{L-1}|\nu_j|^2\le C^2\bar d^2\|\xi\|^2\le C^2\bar d^2\|q\|^2. \label{lemma2.7}
    \end{align}
    Applying the reverse triangle inequality to~\eqref{lemma2.6} and using~\eqref{lemma2.7}, we obtain
    \begin{align*}
        P\|W_{s:s+N-1}^\top q\|&\ge\|H_{n+1}(\alpha V)^\top Mq\|-\|\nu\|\\
        &\ge(\alpha\mu-C\bar d)\|q\|.
    \end{align*}
    Taking the minimum over $\|q\|=1$ proves~\eqref{lemma2_1}. The constants in~\eqref{lemma2.4} depend only on the system matrices and dimensions.
\end{proof}

Lemma 2 ensures $\sigma_{\min}(W_{s:s+N-1})\ge\beta$  whenever $\mu\alpha\ge P\beta+C\bar d$. Although the constants $(\mu, P, C, \bar d)$ are unknown, the data singular value can be checked directly. This motivates increasing the amplitude and stopping when $\sigma_{\min}(W_T)\ge\beta$ (see Algorithm~\ref{alg:main}). Moreover, Lemma~\ref{lemma2} provides the key estimate for the finite-termination guarantee in Theorem \ref{Theorem1}.

\section{Online Input Design}\label{sec4}
\subsection{Algorithm and Finite Termination}
Choose $\alpha_0>0$ and a growth factor $\gamma>1$, and set $\alpha_j=\gamma^j\alpha_0$. For $j=0,1,\ldots$, use $u_{jN+k}=\alpha_jv_{k}$, $0\le k<N$. Algorithm~\ref{alg:main} checks the cumulative data after each step.
{The amplitude increases only if a full interval ends without meeting the stopping criterion; the next interval continues along the same trajectory.}
The first $n$ inputs are zero and $u_n=\alpha_0e_1$.

\begin{algorithm}[t]
    \caption{Online input design}\label{alg:main}
    \textbf{Parameters:} $n,m$, $\alpha_0>0$, $\gamma>1$, $\beta>0$,
    and $V$ in~\eqref{eq:V}.
    \begin{enumerate}
        \item Observe $x_0$; set $W_0$ empty and $j=0$.
        \item Set $\alpha_j=\gamma^j\alpha_0$.
        \item For $k=0,\ldots,N-1$, set $t=jN+k$, apply $u_t=\alpha_jv_k$, observe $x_{t+1}$, and form $W_{t+1}=[\,W_{t}\ w_t\,]$. After each step, if $\sigma_{\min}(W_{t+1})\ge\beta$, then stop and return $T=t+1$, $W_T$, and $X_{+,T}$.
        \item Set $j\gets j+1$ and return to step 2.
    \end{enumerate}
\end{algorithm}

\begin{theorem}\label{Theorem1}
    Under Assumption~\ref{assumption1}, for any $\alpha_0$, $\beta>0$, and $\gamma>1$,  Algorithm~\ref{alg:main} terminates at a finite time $T$. The following statements hold:
    \begin{enumerate}
        \item[(1)] The returned data satisfy
        \begin{align}
            \sigma_{\min}(W_T)&\ge\beta.
            \label{Theorem1_1}
        \end{align}

        \item[(2)] The stopping time satisfies
        \begin{align*}
            T&\le N(J+1),
        \end{align*}
        where
        \begin{align}
            J&=\max\left\{0,
            \left\lceil\log_{\gamma}
            \frac{C\bar d+P\beta}{\mu\alpha_0}
            \right\rceil\right\},
            \label{Theorem1_2}
        \end{align}
        and $\mu,P,C$ are the constants in Lemma~\ref{lemma2}.

        \item[(3)] The applied inputs satisfy
        \begin{align}
            \max_{0\le t<T}\|u_t\|
            &\le\max\left\{\alpha_0,
            \frac{\gamma(C\bar d+P\beta)}{\mu}\right\}.
            \label{Theorem1_3}
        \end{align}
    \end{enumerate}
\end{theorem}

\begin{proof}
    The index $J$ is chosen so that $\mu\gamma^J\alpha_0\ge C\bar d+P\beta$. If Algorithm~\ref{alg:main} has not stopped before time $N(J+1)$, Lemma~\ref{lemma2} and~\eqref{Theorem1_2} give
    \begin{align*}
        \sigma_{\min}(W_{JN:(J+1)N-1})
        &\ge\frac{\mu\gamma^J\alpha_0-C\bar d}{P}
        \ge\beta.
    \end{align*}
    The cumulative data contain this interval, so their Gram matrix satisfies
    \begin{align*}
        W_{N(J+1)}W_{N(J+1)}^\top\succeq\sum_{t=JN}^{(J+1)N-1}w_{t}w_{t}^\top\succeq\beta^2I_{n+m}.
    \end{align*}
    Hence the algorithm stops no later than $N(J+1)$. At the stopping time,~\eqref{Theorem1_1} holds by the stopping criterion.

    Since $T\le N(J+1)$, all applied inputs satisfy $\|u_t\|\le\gamma^J\alpha_0$. If $J=0$, this bound equals $\alpha_0$. If $J>0$,~\eqref{Theorem1_2} gives
    \begin{align*}
        \gamma^J\alpha_{0}&<\frac{\gamma(C\bar d+P\beta)}{\mu}.
    \end{align*}
    This proves~\eqref{Theorem1_3}.
\end{proof}

\begin{remark}\label{remark1}
    The constants $\mu,P,C$ determine the analysis bound in Theorem~\ref{Theorem1}. Neither these constants nor $\bar d$ are required by the algorithm. The algorithm only uses measured singular values to stop. The sample bound depends on the true system, but is uniform over $x_0$ and all disturbances with the given bound. Since the bound in Lemma~\ref{lemma2} is independent of the starting state, the same estimate applies to consecutive intervals without resetting the trajectory.
    The parameter $\gamma$ trades the sample bound against the input-amplitude bound: increasing $\gamma$ cannot increase $J$ but increases the second term in~\eqref{Theorem1_3}.
\end{remark}

\subsection{Common Quadratic Stabilization}
Example~\ref{example1} shows that full row rank alone need not ensure a common stabilizing gain. Theorem~\ref{Theorem1} gives more: for $\alpha_0$ and $\gamma$, the sample bound grows only logarithmically with $\beta$. Together with $\sigma_{\min}(W_T)\ge\beta$, this makes every compatible model approach the true system as $\beta\to\infty$. Consequently, a sufficiently large finite $\beta$ ensures common quadratic stabilization.

\begin{theorem}\label{theorem2}
    Suppose Assumption~\ref{assumption1} holds. For any $\alpha_0>0$ and $\gamma>1$, there exists $\beta_0>0$ such that, for every $\beta\ge\beta_0$, the data $W_T,X_{+,T}$ returned by Algorithm~\ref{alg:main} admit $K$ and $Q\succ0$ satisfying
    \begin{align*}
        (\widetilde A+\widetilde BK)^\top
        Q(\widetilde A+\widetilde BK)-Q\prec0
    \end{align*}
    for all $\widetilde\Theta=[\,\widetilde A\ \widetilde B\,]\in\mathcal C$, where
    \begin{align*}
        \mathcal C=\{\widetilde\Theta:\widetilde D_T\widetilde D_T^\top\preceq T\bar d^2I_n,\widetilde D_T=X_{+,T}-\widetilde\Theta W_T \}.
    \end{align*}
\end{theorem}
\begin{proof}
    Take $\widetilde\Theta\in\mathcal C$. Both $D_T$ and $\widetilde D_T$ have norm at most $\sqrt T\,\bar d$.
    By Theorem~\ref{Theorem1}, $W_TW_T^\dagger=I_{n+m}$ and $\|W_T^\dagger\|\le1/\beta$. Hence,
    \begin{align*}
        \|\widetilde\Theta-\Theta\|&=\|(D_T-\widetilde D_T)W_T^\dagger\|\\
        &\le\frac{2\bar d\sqrt T}{\beta}
        \le\frac{2\bar d\sqrt{N(J+1)}}{\beta},
    \end{align*}
    where $J$ is defined in~\eqref{Theorem1_2}. For fixed $A,B,\bar d,\alpha_0,\gamma$, we have $J=O(\log\beta)$ as $\beta\to\infty$. Thus the model error is $O(\sqrt{\log\beta}/\beta)$, uniformly over $\mathcal C$.

    By controllability, choose a gain $K_0$ such that $A_K=A+BK_0$ is Schur. Let $Q_0\succ0$ satisfy $A_K^\top Q_0A_K-Q_0=-I_n$. For $E=\widetilde A+\widetilde BK_0-A_K$, the preceding bound gives
    \begin{align*}
        \|E\|&\le\sqrt{1+\|K_0\|^2}\,
        \|\widetilde\Theta-\Theta\|\\
        &\le\frac{2\bar d\sqrt{N(J+1)(1+\|K_0\|^2)}}{\beta} =:\varepsilon_\beta.
    \end{align*}
    It follows that
    \begin{align*}
        &(A_K+E)^\top Q_0(A_K+E)-Q_0\\*
        \preceq&(-1+2\|A_K^\top Q_0\|\varepsilon_\beta+\|Q_0\|\varepsilon_\beta^2)\,I_n.
    \end{align*}
    Since $\varepsilon_\beta\to0$, there exists $\beta_0>0$ such that $2\|A_K^\top Q_0\|\varepsilon_\beta +\|Q_0\|\varepsilon_\beta^2<1$ for every $\beta\ge\beta_0$. Thus $K_0$ and $Q_0$ satisfy the strict Lyapunov inequality for all $\widetilde\Theta\in\mathcal C$. Taking $K=K_0$ and $Q=Q_0$ proves the claim.
\end{proof}

\begin{remark}
If $\bar d$ is known, a pair $K,Q$ satisfying Theorem~\ref{theorem2} can be computed by solving the LMI
in~\cite[Theorem~6.25]{vanWaarde2025Book}, with $\Phi_T=\operatorname{diag}(T\bar d^2I_n,-I_T)$. The disturbance bound is needed for the controller design, but not for the input design algorithm. Theorem~\ref{theorem2} guarantees feasibility for sufficiently large $\beta$, and any feasible solution $(P,L)$ yields $K=LP^{-1}$ and $Q=P^{-1}$. In practice, however, a moderately large value of $\beta$ is often sufficient to achieve satisfactory closed-loop performance in data-driven control (see Table \ref{tab:stabilization}).
\end{remark}

\section{Numerical Examples}\label{sec5}

This section illustrates the input design theory with two numerical examples.

\subsection{Two-Mass System: Data Quality and Stabilization}

\begin{figure}[t]
    \centering
    \includegraphics[width=0.9\linewidth]{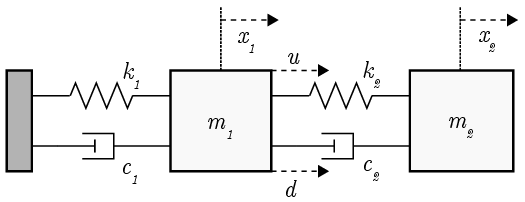}
    \caption{Two-mass system with springs and dampers} \label{fig:two_mass}
\end{figure}

Consider the two-mass system in Fig.~\ref{fig:two_mass}, with two displacements followed by two velocities as the state and a force acting on the first mass. Its continuous-time matrices are~\cite[eq.~(26)]{ODwyer2023}
\begingroup
\setlength{\arraycolsep}{3pt}
\begin{align*}
    A_c&=\begin{bmatrix}
        0&0&1&0\\
        0&0&0&1\\
        -\frac{k_1+k_2}{m_1}&\frac{k_2}{m_1}&-\frac{c_1+c_2}{m_1}&\frac{c_2}{m_1}\\[2pt]
        \frac{k_2}{m_2}&-\frac{k_2}{m_2}&\frac{c_2}{m_2}&-\frac{c_2}{m_2}
    \end{bmatrix},&
    B_c&=\begin{bmatrix}0\\0\\\frac{1}{m_1}\\0\end{bmatrix}.
\end{align*}
\endgroup
The parameters are $m_1=0.5$, $m_2=1.5$, $k_1=k_2=2$,
and $c_1=c_2=1$.
We discretize the model by zero-order hold with the $1\,\mathrm{s}$ sampling period in~\cite[Section~III-B]{ODwyer2023}. We set $x_0=0$, $\alpha_0=0.1$, and $\gamma=2$, and consider
$\beta\in\{0.01,0.03,0.07,0.1\}$. The process disturbances are sampled independently and uniformly
on the sphere $\|d_t\|=0.01$. The methods are compared using the same 100 disturbance sequences.
The method of van Waarde~\cite[Theorem~1 and Remark~1]{vanWaarde2022} uses $\|u_t\|=0.1$ and stops when $W_T$ has full row rank. For controller design, we solve the LMI in~\cite[Theorem~6.25]{vanWaarde2025Book}
with $\bar d=0.01$ and $\Phi_T=\operatorname{diag}(T\bar d^2I_4,-I_T)$.

Table~\ref{tab:stabilization} shows that all collected data matrices have full row rank, but this alone is insufficient for common quadratic stabilization. Increasing $\beta$ improves the fraction of data sets admitting a common stabilizing gain, at the expense of requiring additional samples.

\begin{table}[t]
    \centering
    \caption{Two-mass data collection and stabilization.}\label{tab:stabilization}
    \setlength{\tabcolsep}{3pt}
    \footnotesize
    \begin{tabular}{lccc}
        \toprule
        Input method & $T$ & $\sigma_*$ & Certified\\
        \midrule
        van Waarde~\cite{vanWaarde2022} & 5 & $4.87\!\times\!10^{-5}$ & 0/100\\
        Alg.~\ref{alg:main}, $\beta=0.01$ & 7--19 & 0.01000 & 0/100\\
        Alg.~\ref{alg:main}, $\beta=0.03$ & 18--31 & 0.03002 & 0/100\\
        Alg.~\ref{alg:main}, $\beta=0.07$ & 37--45 & 0.07001 & 43/100\\
        Alg.~\ref{alg:main}, $\beta=0.1$ & 44--47 & 0.10001 & 100/100\\
        \bottomrule
    \end{tabular}
    \par\vspace{2pt}
    \begin{minipage}{\linewidth}
        \footnotesize\raggedright
        $T$: sample count; $\sigma_*$: minimum terminal singular value over 100 data sets;
        Certified: data sets admitting common quadratic stabilization.
    \end{minipage}
\end{table}

\subsection{Servo Drive: Opposing-Load Cancellation}
To illustrate how increasing the input overcomes the disturbance, we simulate the AC servo drive studied experimentally by Li and Zhu~\cite[Section~5.1]{LiZhu2019Servo}. Their Panasonic motor/drive setup has the nominal mechanical model

\begin{align*}
    J_m\ddot\theta+b_m\dot\theta=\tau+\ell,
\end{align*}
with $J_m=1.6\times10^{-4}\,\mathrm{kg\,m^2}$ and $b_m=10^{-3}\,\mathrm{N\,m\,s/rad}$. As in~\cite{LiZhu2019Servo}, the faster current loop is neglected. We use a $10\,\mathrm{ms}$ zero-order hold and exact simulated states, with fixed scales $\theta_s=1\,\mathrm{rad}$, $\omega_s=10\,\mathrm{rad/s}$, and $\tau_s=0.1\,\mathrm{N\,m}$, so that $x_t=[\,\theta_t/\theta_s\quad\dot\theta_t/\omega_s\,]^\top$ and $u_t=\tau_t/\tau_s$.

\begin{figure}[t]
    \centering
    \includegraphics[width=\linewidth]{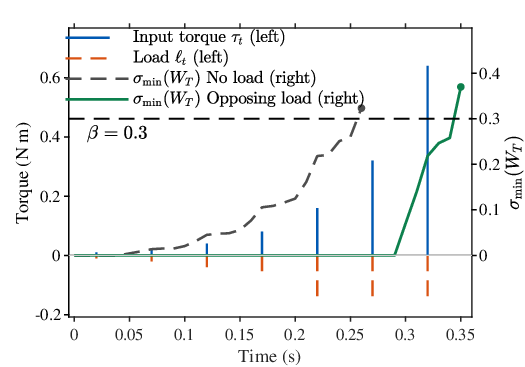}
    \caption{Servo-drive load cancellation. Left axis: input torque and opposing load in the loaded case. Right axis: $\sigma_{\min}(W_T)$ with and without the opposing load.}
    \label{fig:mechanism}
\end{figure}

With $x_0=0$, $\alpha_0=0.1$, $\gamma=2$, and $\beta=0.3$, we compare the no-load case with the opposing load
\begin{align*}
    \ell_t=-\operatorname{sgn}(\tau_t) \min\{|\tau_t|,0.16\,\mathrm{N\,m}\}.
\end{align*}
The normalized net torque is $u_t-\operatorname{sgn}(u_t)\min\{|u_t|,1.6\}$. The load bound equals the peak input torque in the no-load case. As shown in Fig.~\ref{fig:mechanism}, the algorithm stops after $35$ samples with the opposing load and $26$ samples without load, with peak input torques of $0.64\,\mathrm{N\,m}$ and $0.16\,\mathrm{N\,m}$, respectively.

The net torque is zero for the first five nonzero inputs. Subsequent amplitude increases overcome this cancellation and achieve $\sigma_{\min}(W_T)\ge\beta$, showing that successful data collection does not rely on disturbances providing additional excitation.

Keeping all other settings fixed, Table~\ref{tab:gamma} compares different growth factors under the opposing-load law. Larger $\gamma$ reduces the sample count in this example, while the peak input torque varies nonmonotonically as termination occurs after different numbers of amplitude increases.

\begin{table}[t]
    \centering
    \caption{Sensitivity to $\gamma$ under the opposing load.}\label{tab:gamma}
    \setlength{\tabcolsep}{9pt}
    \footnotesize
    \begin{tabular}{ccc}
        \toprule
        $\gamma$ & $T$ & $\tau_{\max}$ ($\mathrm{N\,m}$)\\
        \midrule
        1.25 & 82 & 0.284\\
        1.5  & 51 & 0.384\\
        2    & 35 & 0.640\\
        3    & 25 & 0.810\\
        4    & 21 & 0.640\\
        \bottomrule
    \end{tabular}
    \par\vspace{2pt}
    $\tau_{\max}=\max_{0\le t<T}|\tau_t|$.
\end{table}

\section{Conclusion}\label{sec6}
This paper has proposed an online input design method that guarantees any prescribed positive lower bound on the smallest singular value of the (state, input) data matrix. The guarantee is achieved in a finite number of steps under bounded process disturbances, without requiring knowledge of the system matrices or the disturbance bound. A logarithmic upper bound on the sample count and an explicit bound on the maximum input norm have been derived. For sufficiently large prescribed values, the resulting data have been shown to permit common quadratic stabilization of all compatible systems.

\bibliographystyle{ieeetr}
\bibliography{references}

\end{document}